\documentclass[aps,prd,10pt,twocolumn,superscriptaddress,nofootinbib,floatfix,longbibliography]{revtex4-2}
\usepackage{amsmath}
\allowdisplaybreaks[2]
\usepackage{amssymb,bm,graphicx,dcolumn,booktabs,multirow,xcolor}
\usepackage[colorlinks=true,linkcolor=blue,citecolor=blue,urlcolor=blue]{hyperref}
\newcommand{\EMRI}{\mathrm{EMRI}}

\newcommand{\DM}{\mathrm{DM}}
\newcommand{\msun}{M_\odot}
\newcommand{\dd}{\mathrm{d}}
\newcommand{\CO}{\mathrm{CO}}
\newcommand{\SH}{\mathrm{SH}}

\begin{document}
\title{Impact of Dark-Matter Subhalos on Relaxation and Extreme-Mass-Ratio Inspiral Formation}

\author{Chen Feng}
\email{fengchen23@mails.ucas.ac.cn}
\affiliation{School of Astronomy and Space Science, University of Chinese Academy of Sciences (UCAS), Beijing 100049, China}

\author{Mu-Chun Chen}
\email{chenmuchun@sjtu.edu.cn}
\affiliation{State Key Laboratory of Dark Matter Physics, Tsung-Dao Lee Institute,
Shanghai Jiao Tong University, Shanghai 200240, China}
\affiliation{Key Laboratory for Particle Astrophysics and Cosmology (MOE)
\& Shanghai Key Laboratory for Particle Physics and Cosmology,
Shanghai Jiao Tong University, Shanghai 200240, China}

\begin{abstract}
Extreme-mass-ratio inspirals (EMRIs) form through a competition
between gravitational encounters, which scatter compact objects (COs)
through orbital phase space, and gravitational-wave (GW) emission, 
which drives a fraction of them into long-lived inspirals rather than
direct plunges. Dark-matter (DM) subhalos (SHs), if sufficiently 
massive and compact, can provide an additional source of relaxation 
and modify this balance. In this work, we model SHs as extended 
Plummer perturbers and include their encounters with COs in a 
coupled two-dimensional Fokker--Planck treatment. We find that SHs 
can significantly enhance orbital relaxation even when they contain 
only a small fraction of the total DM mass. In our reference model, 
the stronger relaxation reduces the EMRI-forming region but 
increases the supply of COs enough to enhance the mean EMRI rate 
over the initial $10^5\,\mathrm{yr}$ by a factor 
of $3.75$, while the direct-plunge rate increases by a factor
of $1.69$. These results show that DM substructure
can appreciably modify relaxation-driven EMRI production in 
galactic nuclei.
\end{abstract}
\maketitle

\section{Introduction}
\label{sec:introduction}

Extreme-mass-ratio inspirals (EMRIs) are long-lived gravitational-wave (GW) sources formed when stellar-mass compact objects (COs) spiral into massive black holes~\cite{Amaro-Seoane:2007osp,Amaro-Seoane:2012lgq}, making them key targets for LISA~\cite{LISA:2017pwj,LISA:2024hlh}, TianQin~\cite{TianQin:2015yph,Fan:2020zhy}, and Taiji~\cite{Hu:2017mde}. Thousands of orbital cycles enable precise black-hole measurements and strong-field gravity tests~\cite{Barack:2003fp,Ryan:1995wh,Babak:2017tow,LISA:2022kgy}, while formation rates probe nuclear dynamics~\cite{Alexander:2017rvg,Broggi:2022udp} and combine with detector sensitivity to determine the observable population~\cite{Gair:2004iv,LISA:2022yao}. In dense cusps, two-body relaxation scatters COs onto highly eccentric orbits that either inspiral via GW emission~\cite{Sigurdsson:1996uz,Hopman:2005vr} or plunge directly into the loss cone~\cite{Merritt:2013awa}. Faster relaxation supplies more eccentric progenitors but leaves less time for GW emission before capture; mass segregation~\cite{Hopman:2006xn} as well as coherent torques and relativistic precession~\cite{Rauch:1996fb,Merritt:2011ve} also shape this supply, alongside tidal separation of binaries~\cite{ColemanMiller:2005rm}, gas-disk migration~\cite{Pan:2021ksp}, and massive black-hole binaries~\cite{Mazzolari:2022cho}.

Evidence for dark matter (DM)~\cite{Bertone:2016nfn} comes from
rotation curves~\cite{Lelli:2016zqa}, cluster lensing~\cite{Clowe:2006eq},
and the cosmic microwave background~\cite{Planck:2018vyg}.
The DM density profile in galactic nuclei remains uncertain.
Adiabatic black-hole growth can steepen this profile into a
spike~\cite{Gondolo:1999ef,Sadeghian:2013laa}. Prior studies mainly address how DM modifies individual inspirals~\cite{Barausse:2014tra,Becker:2022wlo} via gravity and accretion~\cite{Eda:2013gg,Yue:2017iwc}, background geometry~\cite{Cardoso:2021wlq,Dai:2023cft}, dynamical friction and spike response~\cite{Eda:2014kra,Kavanagh:2020cfn,Coogan:2021uqv,Wade:2025rkk}, eccentricity evolution~\cite{Becker:2021ivq}, and parameter correlations~\cite{Zhang:2024ugv}, as well as the effects of DM drag on inspiral rates~\cite{Yue:2018vtk,Becker:2024ibd} and self-interacting DM friction on massive black-hole binary GW backgrounds~\cite{Chen:2025jch}. For particle DM, however, the tiny individual particle mass suppresses velocity diffusion, leaving relaxation and relaxation-driven event rates essentially unaffected.

If DM is instead partly bound into subhalos (SHs), this picture changes. In hierarchical structure formation, accreted halos that remain bound become SHs~\cite{Springel:2008cc,Diemand:2008in,Jiang:2014nsa}, and surviving a black hole's tides requires high internal density. Dense halos can form early from enhanced small-scale primordial fluctuations~\cite{Ricotti:2009bs,Delos:2023fpm,Delos:2022pjw}, or later in self-interacting DM when outward heat flow drives gravothermal core collapse~\cite{Balberg:2002ue,Tulin:2017ara}, accelerated by tidal stripping~\cite{Nishikawa2019,Sameie:2019zfo}. Whether either mechanism populates galactic nuclei with SHs of the masses and sizes considered here remains uncertain. Even at fixed mean DM density, massive SHs deliver much larger velocity kicks that can outweigh their rarity and drive appreciable relaxation~\cite{Perets:2006bz}.

Here we test whether SH encounters raise the EMRI rate despite narrowing the inspiral-forming region. Modeling COs as point masses and SHs as Plummer perturbers, whose scale radius sets both close-encounter strength and tidal disruption, we evolve both populations with coupled, orbit-averaged Fokker--Planck equations in energy and angular momentum. Starting from identical CO distributions, our reference nucleus shows that the enhanced flux of tightly bound COs into the loss cone outweighs the contracted inspiral region, raising the mean EMRI rate over the first $10^5\,\mathrm{yr}$.

\section{Relaxation-driven inspirals and the EMRI event rate}
\label{sec:physical_picture}

In our model, a CO moves in the gravitational field of the central
massive black hole of mass $M_\bullet$, while undergoing repeated
gravitational encounters with other COs and, when present, SHs.
The velocity kick from a single encounter can increase or decrease
the CO's angular momentum.
Relaxation through these encounters can scatter the CO onto a highly eccentric orbit, with a
pericenter close to the black hole and an apocenter far away. If GW emission
during the close passages drives orbital decay faster than subsequent
encounters perturb the orbit, the CO undergoes a gradual inspiral and becomes
an EMRI. For COs supplied from larger semimajor axes, GW emission must become
effective at still smaller pericenters to overcome relaxation. The rate therefore
depends on both the supply of eccentric orbits and the competition between
relaxation and GW emission during inspiral
\cite{Freitag:2001wz,Hopman:2005vr,Bar-Or:2015plb}.
Here we consider relaxation through uncorrelated two-body encounters.

For a CO approaching a Schwarzschild black hole from rest at infinity,
the specific angular momentum $J$ has a critical value of $4GM_\bullet/c$,
and the corresponding minimum pericenter $r_p$ is $4GM_\bullet/c^2$.
Here $G$ is Newton's gravitational constant and $c$ is the speed of light.
These thresholds define the loss cone~\cite{Merritt:2013awa,FengTang2026}.
We denote the critical specific angular momentum and pericenter by
$J_{\rm lc}$ and $r_{p,\rm lc}$, respectively.
In the absence of GW dissipation, a CO whose specific angular momentum
falls below $J_{\rm lc}$ plunges directly into the black hole.

To follow how relaxation feeds this region, we use the positive specific
binding energy $E$ and the dimensionless squared angular momentum
$R=J^2/J_c^2(E)=1-e^2$, where $e$ is the orbital eccentricity and
$J_c(E)$ is the specific angular momentum of a circular orbit at the same
energy. For a bound Kepler orbit with semimajor axis $a$,
$E=GM_\bullet/(2a)$.

Since the orbital period is much
shorter than the relaxation time, the evolution of the distribution
function $f_i(E,R,t)$ is described by the orbit-averaged
Fokker--Planck equation
\cite{Lightman:1977zz,Vasiliev:2013az,Merritt:2015kba,Broggi:2022udp},
where $i$ labels the different populations.
The number density per unit energy and per unit $R$ is
$N_i(E,R,t)=C(E)f_i(E,R,t)$.
Here $C(E)=4\pi^2P(E)J_c^2(E)$ is the orbital phase-volume factor,
where $P(E)$ is the Kepler orbital period.
In the fixed Kepler potential, $C(E)$ is independent of time.

The orbit-averaged drift coefficients $A_{E,i}$ and $A_{R,i}$ describe
systematic changes in $E$ and $R$, including the drag caused by dynamical
friction. The orbit-averaged diffusion coefficients $B_{EE,i}$,
$B_{ER,i}$, and $B_{RR,i}$ describe diffusion in the $(E,R)$ plane due
to stochastic perturbations. The mixed coefficient $B_{ER,i}$ accounts
for correlations between the stochastic changes in $E$ and $R$.
We write the Fokker--Planck equation as a conservation law for $N_i$
with two currents:
\begin{align}
 \frac{\partial N_i}{\partial t}
 &=-\frac{\partial F_{E,i}}{\partial E}
   -\frac{\partial F_{R,i}}{\partial R}, \label{eq:fp_system}\\
 F_{E,i}&=A_{E,i}N_i-\frac12\partial_E(B_{EE,i}N_i)
                     -\frac12\partial_R(B_{ER,i}N_i),\nonumber\\
 F_{R,i}&=A_{R,i}N_i-\frac12\partial_E(B_{ER,i}N_i)
                     -\frac12\partial_R(B_{RR,i}N_i).
 \label{eq:fp_flux}
\end{align}
The mixed
coefficient contributes to both currents, whose divergence determines the
evolution of the number distribution. The encounter calculation for these
coefficients is developed in
Sec.~\ref{sec:subhalos} and Appendix~\ref{app:orbital_coefficients}.

This transport brings COs toward the loss cone, but whether they form EMRIs
depends on the competition between relaxation and GW emission. We compare
their characteristic times.

For highly eccentric orbits, the relaxation time is determined by the
low-$R$ limit of the orbit-averaged coefficient $A_R$ introduced above.
We have
\begin{equation}
 \begin{gathered}
 t_{\rm rlx}=\frac{2}{\displaystyle\lim_{R\to0}A_R},\qquad
 t_{\rm rlx,p}=(1-e)t_{\rm rlx},\\
 t_{\rm gw,p}=\frac{1-e}{[\dd(1-e)/\dd t]_{\rm gw}}
 =-\frac{1-e}{(\dd e/\dd t)_{\rm gw}}.
 \end{gathered}
 \label{eq:formation_timescales}
\end{equation}
The limit is taken at fixed $E$ and $t$; the same coefficient can be
obtained from $\lim_{R\to0}A_R=\lim_{R\to0}B_{RR}/(2R)$.
For a Keplerian
orbit, $r_p=a(1-e)$. The subscript $p$ denotes the pericenter-related times.
The derivative $(\dd e/\dd t)_{\rm gw}<0$
includes only the secular eccentricity change caused by GW emission,
given by the Peters
formula~\cite{Peters:1964zz}.

The comparison identifies a GW-dominated region, $t_{\rm gw,p}<t_{\rm rlx,p}$,
and a relaxation-dominated region, $t_{\rm rlx,p}<t_{\rm gw,p}$. For the event-rate
calculation, we apply this comparison at the edge of the loss cone: the
supplied COs are counted as EMRIs when $t_{\rm gw,p}\leq t_{\rm rlx,p}$, and
as direct plunges otherwise.

We first count EMRIs and direct plunges together over the full orbital
domain, $a_{\min}\leq a\leq r_h$, where $r_h$ is the black-hole influence
radius and $a_{\min}$ is the minimum semimajor axis included in the model.
The corresponding energy limits are $E_{\min}=GM_\bullet/(2r_h)$ and
$E_{\max}=GM_\bullet/(2a_{\min})$.
The conservation equation
\eqref{eq:fp_system} therefore gives the total capture rate in one nucleus as
\begin{equation}
 \begin{aligned}
 &\Gamma_{\EMRI}(t)+\Gamma_{\rm plunge}(t)\\
 &\quad=\int_{E_{\min}}^{E_{\max}}\dd E
   \int_{R_{\rm lc}(E)}^1\dd R\\
 &\qquad\times\left(
   \frac{\partial F_{E,\CO}}{\partial E}
   +\frac{\partial F_{R,\CO}}{\partial R}
   \right).
 \end{aligned}
 \label{eq:total_capture_rate}
\end{equation}
The currents $F_{E,\CO}$ and $F_{R,\CO}$ are those defined in
Eq.~\eqref{eq:fp_flux}. The inner integral covers the surviving
angular-momentum range, from the loss-cone boundary $R_{\rm lc}(E)$ to
the circular-orbit value $R=1$. The sign follows from the continuity
equation: the integrated flux divergence is the rate at which this
population is lost.

At the loss-cone boundary, the equality $t_{\rm gw,p}=t_{\rm rlx,p}$
defines a critical semimajor axis $a_{\rm crit}$ and the corresponding
critical binding energy $E_{\rm crit}=GM_\bullet/(2a_{\rm crit})$.
The critical semimajor axis marks the outer extent of the orbits that
can feed EMRIs. If energy transport is negligible ($F_{E,\CO}\simeq0$)
and there is a single transition within the modeled domain, the
contributions to Eq.~\eqref{eq:total_capture_rate} from
$E\geq E_{\rm crit}(t)$ and $E<E_{\rm crit}(t)$ give the EMRI and
direct-plunge rates, respectively.

When energy transport is retained, encounters also move COs between
energy intervals before capture. During the numerical evolution, we
therefore record the population actually removed through the loss cone
in each energy bin. We compare $t_{\rm gw,p}$ and $t_{\rm rlx,p}$ at the
loss-cone boundary for that bin.
The comparison is updated as the distributions and their relaxation
coefficients evolve. Dividing the respective counts by the duration of each
time step gives the two rates.

\section{Subhalo encounters and orbital relaxation}
\label{sec:subhalos}

\subsection{Subhalo structure and tidal survival}
\label{subsec:subhalo_structure}

The microscopic nature of dark matter and its possible nongravitational
interactions remain uncertain~\cite{Bertone:2004pz,Buckley:2017ijx}.
In hierarchical structure formation, smaller DM halos are accreted by
larger systems, and a fraction of them can survive as gravitationally
bound subhalos~\cite{Springel:2008cc,Diemand:2008in}.
The smallest scales on which these structures form depend on the
particle properties of DM~\cite{Green:2005fa,Bringmann:2009vf}.
Additional compact or dense substructures
may also arise in scenarios with enhanced small-scale primordial density
perturbations~\cite{Ricotti:2009bs,Scott:2009tu,Delos:2023fpm,Delos:2018ueo}.
Their abundance, internal
structure, and survival depend on both the formation history and the
underlying DM model
\cite{Diemand:2005vz,Berezinsky:2014wya,vandenBosch:2017ynq}.
Microlensing constrains such extended populations, with a sensitivity
that depends on both their mass and internal size
\cite{Croon:2020wpr,Croon:2020ouk}.

To study their dynamical effect without specifying a formation mechanism,
we describe each DM subhalo phenomenologically as
an extended gravitating perturber with total mass $m_{\SH}$ and characteristic
size $b$. We adopt a Plummer model, whose internal density and gravitational
potential are
\begin{equation}
 \begin{aligned}
 \rho_{\rm int}(s)&=\frac{3m_{\SH}}{4\pi b^3}
       \left(1+\frac{s^2}{b^2}\right)^{-5/2},\\
 \Phi_{\SH}(s)&=-\frac{Gm_{\SH}}{\sqrt{s^2+b^2}}.
 \end{aligned}
 \label{eq:plummer}
\end{equation}
Here $b$ denotes the Plummer scale radius, $s$ is the distance from the
center of an individual subhalo, and $\Phi_{\SH}(s)$ is its gravitational
potential. For $s\gg b$, the potential approaches the point-mass form,
$\Phi_{\SH}(s)\simeq-Gm_{\SH}/s$. At closer separations, the finite size
softens the gravitational interaction and suppresses the encounter
deflection relative to a point mass with the same total mass, incoming
relative speed, and impact parameter.
Finite-size effects on dynamical friction and on the stochastic
gravitational field of extended populations have been studied in
broader galactic settings~\cite{Esquivel:2008gc,Penarrubia:2017nzw}.

The internal profile $\rho_{\rm int}(s)$ describes one subhalo. The
population is instead described as a function of the galactocentric
radius $r$, the distance of a subhalo's center from the black hole.
Its mass density at time $t$ is
\[
 \rho_{\SH}(r,t)=m_{\SH}n_{\SH}(r,t),
\]
where $n_{\SH}(r,t)$ is the number of subhalos per unit spatial volume.

For $m_{\SH}\ll M_\bullet$, equating the circular-orbit tidal-radius
estimate in a Kepler potential to the Plummer scale $b$ gives an effective
disruption radius~\cite{vandenBosch:2017ynq},
\begin{equation}
 r_{\rm dis}\simeq b
       \left(\frac{3M_\bullet}{m_{\SH}}\right)^{1/3}.
 \label{eq:rdis}
\end{equation}
We use $r_{\rm dis}$ as the minimum pericenter for SH survival, with an
order-unity uncertainty in this tidal estimate.
SHs can survive outside disruption radii
of order $10^{-5}$--$10^{-3}\,\mathrm{pc}$, or smaller for more compact SHs.
The region supplying EMRIs in classical stellar-relaxation models has a
characteristic scale of $10^{-2}\,\mathrm{pc}$~\cite{Hopman:2006pv}.
Thus SHs can survive in the EMRI formation region.

For $a>r_{\rm dis}$, setting $r_p=r_{\rm dis}$ gives
$e=1-r_{\rm dis}/a$ and hence the SH loss boundary
\begin{equation}
 R_{\rm dis}(a)=
 \begin{cases}
 2r_{\rm dis}/a-(r_{\rm dis}/a)^2,&a>r_{\rm dis},\\
 1,&a\leq r_{\rm dis}.
 \end{cases}
 \label{eq:disruption_boundary}
\end{equation}
At a given $a$, SH orbits with $R\leq R_{\rm dis}(a)$ are excluded, while
those with $R>R_{\rm dis}(a)$ satisfy the survival condition. If
$a\leq r_{\rm dis}$, even a circular orbit has $r_p\leq r_{\rm dis}$,
so no surviving SH orbit exists at that semimajor axis.

For surviving SHs, both $m_{\SH}$ and $b$ remain fixed while their orbital
distribution evolves. We neglect continuous tidal mass loss, tidal heating
of the internal motions, and the resulting changes of the internal density
profile. All encounter moments derived below refer to the SH population
that satisfies Eq.~\eqref{eq:disruption_boundary}.

\subsection{Encounter moments and orbital averaging}
\label{sec:encounters}
\label{subsec:analytic-calculation}

\begin{figure}[!htbp]
 \centering
 \includegraphics[width=\columnwidth]{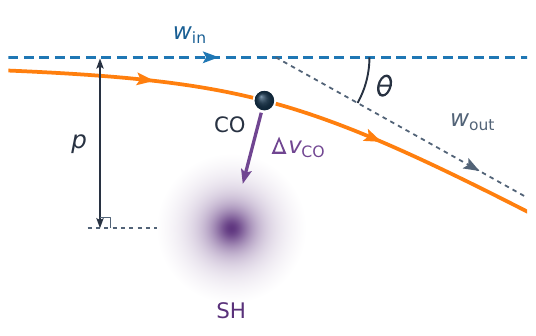}
 \caption{Local CO--SH encounter at impact parameter $p$.
 The orange curve shows the CO's trajectory relative to the SH.
 The relative velocity turns from $\bm w_{\rm in}=\bm w$ to
 $\bm w_{\rm out}$ through an angle $\theta$. The purple arrow
 marks the direction of the CO's net velocity change $\Delta\bm v_{\rm CO}$.}
 \label{fig:co_sh_encounter}
\end{figure}

The compact SHs considered here have Plummer
radii $b\sim10^{-7}$--$10^{-5}\,\mathrm{pc}$. We describe their contribution to relaxation through
encounters between well-separated objects, for which $b\ll s$ and
$b\ll p$. Here $s$ is the instantaneous separation of the CO and SH
centers, and $p$ is the impact parameter of their incoming relative
trajectory (Fig.~\ref{fig:co_sh_encounter}).
We adopt $b=10^{-6}\,\mathrm{pc}$ and a fixed lower
impact-parameter cutoff $p_{\min}=10^{-5}\,\mathrm{pc}=10b$ for the
numerical calculations below. Thus $b/p\leq0.1$ throughout the adopted
impact-parameter range. The size expansion applies to encounters whose
separations remain large compared with $b$, including at closest approach
after gravitational focusing.

Let $i$ denote either the CO or the SH and $j$ its encounter partner.
Their individual masses are $m_i$ and $m_j$, and their velocities in the
central black-hole frame are $\bm v_i$ and $\bm v_j$.
We write $M_{\rm tot}=m_i+m_j$ for the pair mass and
$\bm w=\bm v_i-\bm v_j$, with $w=|\bm w|$, for the incoming relative
velocity. The relative separation vector $\bm s$ points from $j$ to $i$,
with $s=|\bm s|$. During a local encounter, we calculate the velocity
changes caused by the mutual force relative to the unperturbed motion
in the smooth central potential. Expanding the Plummer interaction gives
the pair potential energy $U(s)$ and the relative equation of motion,
\begin{equation}
 \begin{aligned}
 U(s)&=-\frac{Gm_i m_j}{s}
       \left[1-\frac{b^2}{2s^2}
       +O\!\left(\frac{b^4}{s^4}\right)\right],\\
 \ddot{\bm s}&=-\frac{GM_{\rm tot}}{s^3}
       \left[1-\frac{3b^2}{2s^2}
       +O\!\left(\frac{b^4}{s^4}\right)\right]\bm s.
 \end{aligned}
 \label{eq:encounter_expansion}
\end{equation}
Dots denote time derivatives during the encounter. The leading force
gives the point-mass hyperbolic trajectory, while the $b^2$ term weakens
the attraction and provides its first finite-size correction. Solving
with the same incoming speed and impact parameter gives the perturbed
orbit derived in Appendix~\ref{app:plummer_subhalo_diffusion}.

The incoming and outgoing asymptotes of this trajectory determine the
deflection angle $\theta$. Writing the gravitational-focusing parameter
as $\eta=GM_{\rm tot}/(pw^2)$, we obtain
\begin{equation}
 \begin{aligned}
 \theta(p,w)&=2\arctan\eta-\frac{b^2}{p^2}\mathcal F(\eta)+O(b^4),\\
 \mathcal F(\eta)&=\frac{\eta(3\eta^2+2)}{1+\eta^2}
       +\frac32\eta^2(\pi+2\arctan\eta).
 \end{aligned}
 \label{eq:theta_full}
\end{equation}
Here $\mathcal F$ is the dimensionless finite-size correction, and
$O(b^4)$ denotes fourth and higher orders at fixed $p$ and $w$.
The full dependence on $\eta$ is retained. Since the relative speed is
unchanged between the incoming and outgoing asymptotes, its longitudinal
and transverse changes are $\Delta w_\parallel=w(\cos\theta-1)$ and
$\Delta w_\perp=w\sin\theta$. Substituting the expanded angle gives
\begin{equation}
 \begin{aligned}
 \Delta w_\parallel&=-\frac{2w\eta^2}{1+\eta^2}
   +\frac{2wb^2\eta\mathcal F(\eta)}{p^2(1+\eta^2)}+O(b^4),\\
 \Delta w_\perp&=\frac{2w\eta}{1+\eta^2}
   -\frac{wb^2(1-\eta^2)\mathcal F(\eta)}{p^2(1+\eta^2)}+O(b^4).
 \end{aligned}
 \label{eq:relative_kicks}
\end{equation}
These components refer to the incoming relative velocity $\bm w$.
Together with the orientation of the encounter plane, they specify the
vector change $\Delta\bm w$.

To obtain the change of each object's orbit about the central black hole,
we return to the black-hole frame. Conservation of the pair's
center-of-mass velocity under the mutual force gives
$\Delta\bm v_i=(m_j/M_{\rm tot})\Delta\bm w$ and
$\Delta\bm v_j=-(m_i/M_{\rm tot})\Delta\bm w$.
Thus the momentum changes are equal and opposite, while the lighter
object receives the larger velocity change. For either species $i$,
we project its change along its initial orbital velocity and into the
plane perpendicular to that velocity:
\begin{equation}
 \begin{aligned}
 \Delta v_{\parallel,i}&=\Delta\bm v_i\cdot\frac{\bm v_i}{v_i},\\
 (\Delta v_{\perp,i})^2&=|\Delta\bm v_i|^2-(\Delta v_{\parallel,i})^2.
 \end{aligned}
 \label{eq:target_kick_projections}
\end{equation}
Here $v_i=|\bm v_i|$, and the transverse squared change sums both
directions perpendicular to $\bm v_i$. The
projection for each orientation of the encounter plane is given in
Appendix~\ref{app:plummer_subhalo_diffusion}.

At galactocentric radius $r$ and population age $t$, let
$f_j(\bm v_j,r,t)$ be the local velocity distribution of the field
species, normalized by $\int f_j\,\dd^3v_j=n_j(r,t)$, where $n_j$ is its
number density. This is the same distribution $f_j(E,R,t)$ introduced
in Sec.~\ref{sec:physical_picture}, evaluated at the field object's local
orbital coordinates. An element of the encounter rate is
$w f_j\,\dd^3v_j\,p\,\dd p\,\dd\beta$, where
$\beta\in[0,2\pi)$ specifies the impact-parameter azimuth around $\bm w$.
For a target of species $i$ and field objects of species $j$, the local
velocity moments per unit time are
\begin{equation}
 D^{i\leftarrow j}[X]
 =\int\dd^3v_j\,f_j
   \int_{p_{\min}}^{p_{\max}}p\,\dd p
   \int_0^{2\pi}\dd\beta\,w\,X.
 \label{eq:local_encounter_moments}
\end{equation}
Here $X$ denotes $\Delta v_{\parallel,i}$, $(\Delta v_{\parallel,i})^2$,
or $(\Delta v_{\perp,i})^2$. The first choice gives the systematic
drift along $\bm v_i$, including dynamical friction; the other two
give the parallel and transverse diffusion coefficients, respectively.
We retain terms through $O(b^2)$ in both squared increments.
The impact-parameter integrals and their closed forms are given in
Appendix~\ref{app:plummer_subhalo_diffusion}.
In the limit $b\to0$, the finite-size corrections vanish and the
encounter law reduces to that of two point particles. With the same
individual masses, field distribution, and impact-parameter limits,
the velocity moments therefore recover the point-mass scattering
results~\cite{Chandrasekhar:1943ys,Rosenbluth:1957zz}.
Appendix~\ref{app:standard_limit} shows their reduction to
the standard isotropic coefficients when $p_{\min}\to0$ at fixed
$p_{\max}$, providing a consistency check of the derivation.

Because $E$ and $R$ depend nonlinearly on velocity, both the first-
and second-order velocity moments contribute to their mean changes.
For the angular-momentum moments, the relevant directional components
and correlations are evaluated using the same encounter integrals,
with the full angular dependence of the field distribution retained
when it is anisotropic. The explicit transformations are given in
Appendix~\ref{app:orbital_coefficients}.

The contributions from the CO and SH populations add to give the total
local moments $D_i[\cdots]$. Since an orbit samples different parts of
the nucleus, its evolution depends on the average of these moments
over one Keplerian period. This average weights each location by the
time spent there, while the field distributions are assumed to remain
fixed over a single orbit. Denoting the orbital average by an overbar,
we obtain
\begin{equation}
 \begin{aligned}
 A_{E,i}&=\overline{D_i[\Delta E]},&
 A_{R,i}&=\overline{D_i[\Delta R]},\\
 B_{EE,i}&=\overline{D_i[(\Delta E)^2]},&
 B_{ER,i}&=\overline{D_i[\Delta E\Delta R]},\\
 B_{RR,i}&=\overline{D_i[(\Delta R)^2]}.
 \end{aligned}
 \label{eq:moment_convention}
\end{equation}
These orbital moments are the drift and diffusion coefficients in
the Fokker--Planck equation of Sec.~\ref{sec:physical_picture}.
Each coefficient contains contributions from both field populations,
so the evolution of either population changes the relaxation
experienced by both.

\section{Orbital relaxation in nuclei with subhalos}
\label{sec:coefficients}

\subsection{The nuclear environment}
\label{subsec:nuclear_model}
\label{subsec:coupled_relaxation}

We consider a family of spherical galactic nuclei, each characterized
by its central black-hole mass $M_\bullet$. This mass is related to
the one-dimensional stellar velocity dispersion $\sigma$ outside the
influence region through the empirical $M_\bullet$--$\sigma$
relation~\cite{Gultekin:2009qn,Kormendy:2013dxa},
\begin{equation}
 \sigma=70\,\mathrm{km\,s^{-1}}
 \left(\frac{M_\bullet}{1.53\times10^6\msun}\right)^{1/4.24}.
 \label{eq:nuclear_velocity_dispersion}
\end{equation}
The corresponding influence radius is
\begin{equation}
 r_h=\frac{GM_\bullet}{\sigma^2}.
 \label{eq:nuclear_scaling}
\end{equation}
We consider
orbits with $a_{\min}=4GM_\bullet/c^2\leq a\leq r_h$, subject to
the capture and survival conditions in Secs.~\ref{sec:physical_picture}
and \ref{subsec:subhalo_structure}.
These nuclear scales enter the relaxation and inspiral times, making
$M_\bullet$ an important input to EMRI-rate estimates~\cite{Hopman:2009gd}.

We characterize the initial CO
population by the individual mass $m_{\CO}$, the enclosed mass
$M_{\CO}(<r_h)$, and the density slope $\gamma_{\CO}$.
For any component $i$, the initial mass enclosed within $r_h$ is
\[
 M_i(<r_h)=4\pi\int_0^{r_h}\rho_i(r,0)r^2\,\dd r.
\]
Two-body relaxation can
establish a central density cusp. For a relaxed single-mass population,
the Bahcall--Wolf solution gives $\gamma_{\CO}=7/4$
\cite{Bahcall:1976aa,Vasiliev:2017sbo}, whereas mass
segregation in a multicomponent system can produce different cusp
slopes for components of different
masses~\cite{Freitag:2006qf,Alexander:2008tq,Preto:2009kd,Amaro-Seoane:2010dzj}.

The DM distribution also reflects the history of the nucleus
\cite{Ullio:2001fb}.
Adiabatic black-hole growth can steepen a DM cusp, whereas stellar
scattering can heat and deplete it~\cite{Gondolo:1999ef,Merritt:2003qk}.
Relaxation can also regenerate a shallower DM cusp after an earlier
depletion~\cite{Merritt:2006mt}.
Stellar-orbit measurements constrain the total extended mass, including
DM, as illustrated by Galactic-center
observations~\cite{GRAVITY:2024tth}. These constraints leave
room for different DM distributions in galactic nuclei. We describe
the SH population in the same way as the COs, using an individual
mass $m_{\SH}$, an enclosed mass $M_{\SH}(<r_h)$, and a density profile
$\rho_{\SH}(r,0)$.

\begin{samepage}
For the reference family, we adopt
\begin{equation}
 \begin{aligned}
 M_{\CO}(<r_h)&=M_{\DM}(<r_h)=M_\bullet,\\
 M_{\SH}(<r_h)&=0.01M_{\DM}(<r_h).
 \end{aligned}
 \label{eq:mass_normalization}
\end{equation}
\end{samepage}
Here $M_{\DM}$ includes both smooth DM and SHs. These masses refer to
the initially isotropic populations before capture and tidal removal.
The SH fraction of one percent is motivated by microlensing limits
over parts of the relevant lens mass and size range. Those limits
depend on the internal lens profile and the assumed Galactic
population~\cite{Croon:2020wpr}. We apply this fraction to the
total DM mass within $r_h$; the local SH fraction can vary with radius.
The choices for $M_{\CO}$ and $M_{\DM}$ define a dense reference
nucleus and are independent of the microlensing constraint.

\begin{samepage}
For an isotropic population in a Kepler potential, a power-law
density profile corresponds to
\begin{equation}
 \begin{aligned}
 \rho_i(r,0)&\propto r^{-\gamma_i},\\
 f_i(E,0)&\propto E^{\gamma_i-3/2},\\
 N_i(E,R,0)&\propto E^{\gamma_i-4}.
 \end{aligned}
 \label{eq:initial_cusp}
\end{equation}
\end{samepage}
These relations specify the initial CO and SH distributions, with
$1/2<\gamma_i<3$. We choose $\gamma_{\CO}=7/4$ and vary
$\gamma_{\SH}$, with the enclosed masses specified by
Eq.~\eqref{eq:mass_normalization}.

Orbits already inside the capture or disruption regions
are excluded, and the surviving distributions decline toward their
loss boundaries according to the Cohn--Kulsrud
profile~\cite{Vasiliev:2013az,Merritt:2013awa}.

We evolve both populations with the coupled Fokker–Planck equations, including the mixed diffusion term. COs are treated as point masses in every encounter. For a CO–CO pair the interaction energy is $-G m_{\rm CO}^2/s$. For a CO–SH pair it is $m_{\rm CO}\Phi_{\rm SH}(s)$, where the Plummer scale $b = 10^{-6}\ {\rm pc}$ belongs to the SH. For SH–SH encounters we adopt the same $b$ as an effective softening scale for the pair.

In all three channels, the dominant point-mass scattering depends only logarithmically on the impact-parameter cutoffs through $\ln(p_{\max}/p_{\min})$. We set $p_{\max}=r_h$ and $p_{\min}=10^{-5}\,\mathrm{pc}$ across all models. This gives a representative Coulomb logarithm of $\ln(p_{\max}/p_{\min}) \simeq 11\text{--}12$ over the black-hole mass range considered here (e.g., $\simeq 12.3$ for $M_\bullet = 4\times 10^6\,M_\odot$), comparable to the typical values adopted in galactic-nucleus relaxation models. We remove COs by capture and SHs by capture or disruption, using a loss-cone prescription that allows for both slow and rapid replenishment by encounters.

\subsection{Subhalo contributions to diffusion and relaxation}
\label{subsec:relaxation_results}

Our reference comparison uses two nuclei with the same initial CO
population. Both have
$M_\bullet=4\times10^6\msun$, $m_{\CO}=1\msun$,
$\gamma_{\CO}=7/4$, and the mass normalization of
Eq.~\eqref{eq:mass_normalization}. The SH population has
$m_{\SH}=100\msun$, $\gamma_{\SH}=2.3$, and
$b=10^{-6}\,\mathrm{pc}$, giving
$r_{\rm dis}=4.93\times10^{-5}\,\mathrm{pc}$.
The nuclear scales are $\sigma=87.81\,\mathrm{km\,s^{-1}}$,
$r_h=2.2313\,\mathrm{pc}$, and
$a_{\min}=7.657\times10^{-7}\,\mathrm{pc}$.
The coefficients and characteristic times in this subsection describe
the initial state, $t=0$.

At a fixed mass density, fewer but more massive
perturbers produce stronger velocity diffusion: the leading
contribution from population $j$ is weighted by
$m_j^2n_j=m_j\rho_j$. The encounter strength also depends on their
velocities and finite size. In the reference model, individual SHs
are much more massive than COs, and their steeper density profile
concentrates more of the SH population toward the inner nucleus.
Both properties favor a substantial contribution to CO relaxation.

\begin{figure}[t]
 \includegraphics[width=\columnwidth]{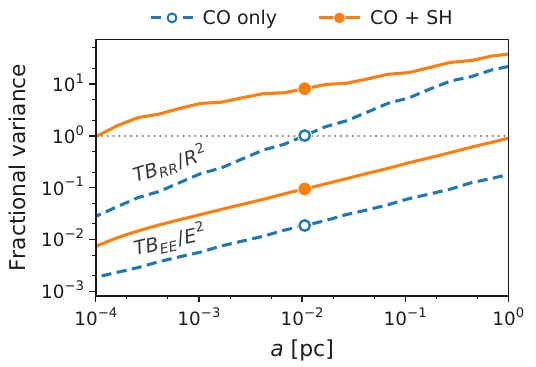}
 \caption{Initial CO diffusion near the loss cone. We evaluate
 $TB_{EE}/E^2$ and $TB_{RR}/R^2$ on the same orbits without SHs
 (blue dashed) and with SHs (orange solid), using
 $T=10^5\,\mathrm{yr}$. Circles mark $a=1.060\times10^{-2}\,\mathrm{pc}$;
 the dotted line marks unit fractional variance.}
 \label{fig:coefficients}
\end{figure}

Figure~\ref{fig:coefficients} shows this effect for highly eccentric
COs near the loss cone. To compare energy and angular-momentum
diffusion on a common scale, we plot $TB_{EE}/E^2$ and $TB_{RR}/R^2$
with $T=10^5\,\mathrm{yr}$. These dimensionless quantities describe
the variance of fractional changes that would accumulate over $T$
at the initial diffusion rates.

At $a=1.060\times10^{-2}\,\mathrm{pc}$, adding SHs increases
$TB_{EE}/E^2$ from $0.0185$ to
$0.0944$, and $TB_{RR}/R^2$ from
$1.01$ to $8.14$.
Angular momentum still changes more rapidly than binding energy
for these nearly plunging orbits, but SH encounters strengthen
both processes.
Angular-momentum diffusion brings COs toward the loss cone, while
energy transport changes their semimajor axes and redistributes
the population that can supply capture orbits. These energy changes
also affect whether a CO is tightly bound enough to complete an
inspiral before further encounters perturb it.

\begin{figure}[!htbp]
 \includegraphics[width=\columnwidth]{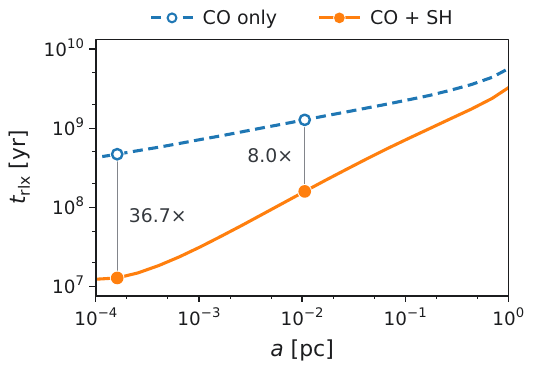}
 \caption{Initial CO relaxation time $t_{\rm rlx}$
 [Eq.~\eqref{eq:formation_timescales}] without SHs (blue dashed)
 and with SHs (orange solid). Labels give the reduction factors
 at the marked points. The steeper SH cusp causes a larger
 reduction at smaller $a$.}
 \label{fig:relaxation_times}
\end{figure}

This stronger diffusion shortens the relaxation time, as shown in
Fig.~\ref{fig:relaxation_times}. Without SHs, the relaxation time
decreases only gently toward the black hole.
With SHs, the initial relaxation time at
$a=1.060\times10^{-2}\,\mathrm{pc}$ decreases from
$1.274\times10^{9}$ to $1.586\times10^{8}\,\mathrm{yr}$,
a reduction by a factor of $8.0$.
At $a=1.612\times10^{-4}\,\mathrm{pc}$, the reduction reaches a factor
of $36.7$.

For highly eccentric orbits, the relevant competition with GW
emission occurs on the shorter timescale
$t_{\rm rlx,p}$. At the loss-cone boundary near
$a=1.060\times10^{-2}\,\mathrm{pc}$, this time decreases from
$1.841\times10^{5}$ to $2.291\times10^{4}\,\mathrm{yr}$.
SHs can therefore affect the fate of these eccentric orbits within
$10^5\,\mathrm{yr}$. Stronger relaxation enhances the supply of COs 
to capture orbits, but also increases the flux into the direct-plunge 
region of phase space.

\section{Subhalo effects on EMRI formation and capture rates}
\label{sec:capture_results}

\subsection{The EMRI-forming region in orbital phase space}
\label{sec:phase_space}

We use the same reference nuclei to examine the competition between GW emission and relaxation in orbital phase space. In the $(R,E)$ plane, the loss cone is defined by $R\leq R_{\mathrm{lc}}(E)$, with non-captured orbits lying to the right of the boundary. At fixed $M_\bullet$, the presence of SHs does not alter this capture boundary, but it does enhance relaxation and thereby shifts the balance between orbital relaxation and GW-driven inspiral.

The GW contribution is determined by the orbit-averaged eccentricity
change~\cite{Peters:1964zz},
\begin{equation}
 \begin{aligned}
 \left(\frac{\dd e}{\dd t}\right)_{\rm gw}
 &=-\frac{304G^3M_\bullet m_{\CO}(M_\bullet+m_{\CO})}
 {15c^5a^4R^{5/2}}\\
 &\quad\times e\left(1+\frac{121}{304}e^2\right),
 \end{aligned}
 \label{eq:peters}
\end{equation}
where $e=\sqrt{1-R}$ and $a=GM_\bullet/(2E)$. This fixes the GW timescale for a given CO orbit, which is unchanged by the presence of SHs. The SHs instead reduce $t_{\rm rlx,p}$ by enhancing orbital scattering. As a result, the condition $t_{\rm gw,p}<t_{\rm rlx,p}$ is satisfied over a smaller region of phase space.

\begin{figure}[!htbp]
 \centering
 \includegraphics[width=\columnwidth]{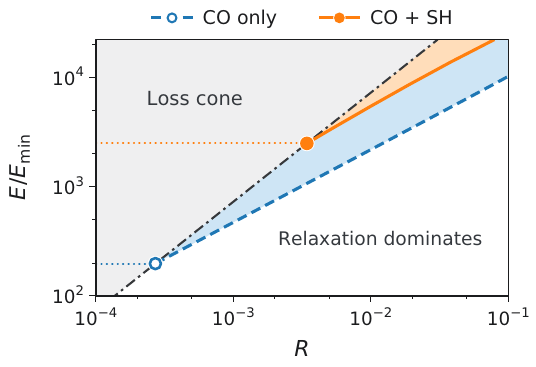}
 \caption{Initial competition between GW emission and relaxation in
 the reference nucleus, with $E_{\min}=GM_\bullet/(2r_h)$.
 The blue dashed and orange solid curves mark
 $t_{\rm gw,p}=t_{\rm rlx,p}$ [Eq.~\eqref{eq:formation_timescales}]
 without and with SHs, respectively. The dash-dotted line bounds
 the common loss cone (gray). GW emission dominates in the light
 orange region for both models and in the light blue region only
 without SHs. Open and filled circles mark the respective
 intersections with the loss-cone boundary; horizontal dotted
 lines mark the critical energies.}
 \label{fig:phase_space}
\end{figure}

The resulting contraction of the GW-dominated region is apparent
in Fig.~\ref{fig:phase_space}. At the loss-cone boundary, the
critical semimajor axis decreases from
$a_{\rm crit}=1.130\times10^{-2}\,\mathrm{pc}$ to
$8.939\times10^{-4}\,\mathrm{pc}$, a factor of approximately
$12.6$. The critical binding energy therefore
increases. In the presence of SHs, COs must reach more tightly
bound orbits before GW emission can overcome the stronger
scattering.

The loss-cone boundary and the equal-time curve have different
physical roles. The first specifies capture, while the second
identifies which of the supplied orbits satisfy our criterion for
successful inspiral. Although SHs reduce the range of
orbits that can feed EMRIs, the rate also depends on how many COs
reach that range and how quickly encounters bring them to the loss
cone.
The boundary in this comparison follows the adopted timescale
criterion. More detailed orbital calculations show that some objects
around lower-mass central black holes can form ``cliffhanger'' EMRIs
from outside the conventional critical semimajor axis
\cite{Qunbar:2023vys,Mancieri:2024sfy}.

\subsection{EMRI and direct-plunge rates}
\label{sec:rates}

\begin{figure}[t]
 \centering
 \includegraphics[width=\columnwidth]{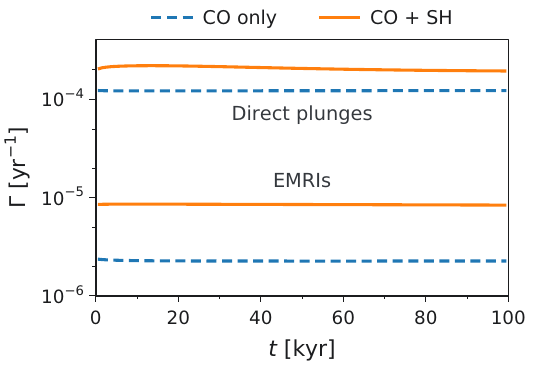}
 \caption{EMRI and direct-plunge rates during the initial
 $10^5\,\mathrm{yr}$ for the reference nucleus in
 Fig.~\ref{fig:phase_space}, with $m_{\SH}=100\,\msun$ and
 $\gamma_{\SH}=2.3$. For both event types, blue dashed curves show
 the CO-only model and orange solid curves show the CO--SH model.
 Rates are averaged over successive
 $1000\,\mathrm{yr}$ intervals. Both nuclei start from the same CO
 distribution, with SH survival set by Eq.~\eqref{eq:disruption_boundary}.}
 \label{fig:rates}
\end{figure}

\begin{figure*}[t]
 \centering
 \includegraphics[width=\textwidth]{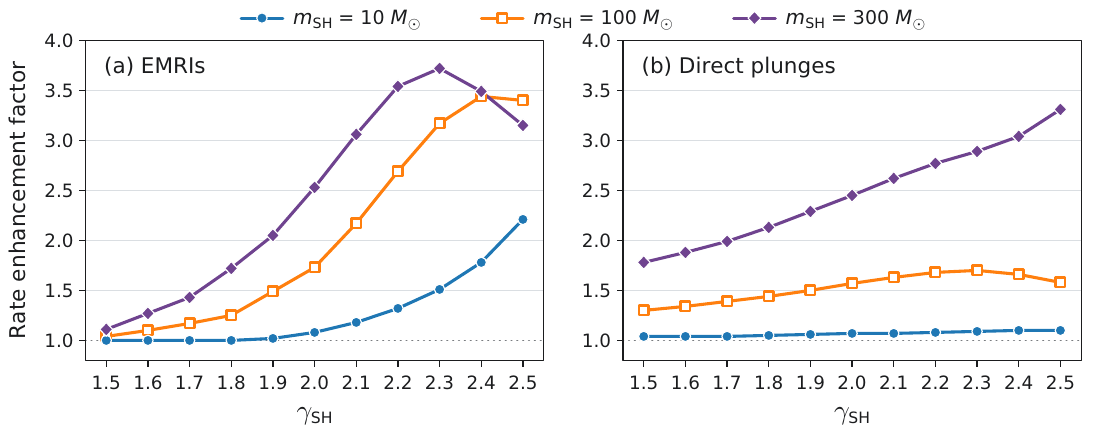}
 \caption{Rate enhancement factors for (a) EMRIs and (b) direct plunges
 as functions of the initial SH density slope $\gamma_{\SH}$ at
 $M_\bullet=10^6\,\msun$. Each point gives the rate with SHs divided
 by the matched CO-only rate; dotted lines mark unity. Rates are
 per nucleus and are averaged over the initial $10^5\,\mathrm{yr}$.
 For the $m_{\SH}=10$, $100$, and $300\,\msun$ series, the CO-only
 EMRI rates are $(3.01,3.00,3.01)\times10^{-6}\,\mathrm{yr}^{-1}$,
 respectively. The CO-only direct-plunge rate is
 $9.67\times10^{-5}\,\mathrm{yr}^{-1}$ for all three series.
 Fixed inputs are $m_{\CO}=1\,\msun$, $\gamma_{\CO}=7/4$, and
 $b=10^{-6}\,\mathrm{pc}$, with the normalization of
 Eq.~\eqref{eq:mass_normalization} and the disruption radius of Eq.~\eqref{eq:rdis}.}
 \label{fig:rate_enhancement}
\end{figure*}

Figure~\ref{fig:rates} shows that both rates increase when SHs are
present, with a larger relative increase for EMRIs. The mean EMRI rate rises
from $2.27\times10^{-6}$ to $8.51\times10^{-6}\,\mathrm{yr}^{-1}$,
an enhancement by a factor of $3.75$. The mean
direct-plunge rate increases from $1.23\times10^{-4}$ to
$2.08\times10^{-4}\,\mathrm{yr}^{-1}$, a factor of
$1.69$.

Thus, although SHs reduce the region of phase space from which
successful inspirals can occur, the enhanced supply of COs into that
region more than compensates for its contraction in the reference
model. The EMRI curves vary only weakly over the displayed
time interval. This is consistent with the long overall relaxation
times in Fig.~\ref{fig:relaxation_times}: the eccentric orbits near
capture can respond to SH encounters while the bulk cusp changes
more slowly. The rates describe this early stage of evolution in
a nucleus without external supply. They do not establish
a long-term steady state.
On longer timescales, evolution of the nuclear populations can change
the orbital supply and the capture rates, as found in time-dependent
Fokker--Planck models~\cite{Broggi:2022udp}.

The magnitude of the enhancement depends on the SH population.
Figure~\ref{fig:rate_enhancement} shows the results for a second family of nuclei with
$M_\bullet=10^6\,M_\odot$, spanning 33 combinations of
$m_{\rm SH}=10$, $100$, and $300\,M_\odot$ and
$1.5\leq\gamma_{\rm SH}\leq2.5$ in steps of $0.1$, while keeping
the initial CO profile and the total SH mass within $r_h$ fixed.
Increasing the individual SH mass $m_{\rm SH}$ therefore reduces the
number of SHs within $r_h$. At a given local SH mass density, however,
their leading contribution to diffusion scales as $m_{\rm SH}\rho_{\rm SH}$.
More massive SHs of the same size can also survive closer to the
central black hole. The slope $\gamma_{\rm SH}$ controls where this
additional relaxation is concentrated, with steeper profiles placing
a larger fraction of the SH population at small radii.

For low-mass SHs and shallow cusps, the EMRI rate remains nearly
unchanged. Among the 33 models in Fig.~\ref{fig:rate_enhancement},
the EMRI enhancement peaks at $3.72$, whereas the direct-plunge
enhancement ranges from $1.04$ to $3.31$. The EMRI enhancement is
not monotonic in either SH mass or concentration. For example, for
$m_{\rm SH}=300\,M_\odot$, it reaches $3.72$ at
$\gamma_{\rm SH}=2.3$ and decreases to $3.15$ at
$\gamma_{\rm SH}=2.5$, while the corresponding direct-plunge
enhancement increases from $2.89$ to $3.31$.

A steeper SH density profile can enhance relaxation in the inner
nucleus without increasing the total flux into the loss cone.
Stronger relaxation there confines successful inspirals to more
tightly bound orbits. Additional flux delivered within the
GW-dominated region can therefore enhance the EMRI rate, whereas
flux supplied outside that region primarily increases the number of
direct plunges. The competition between these two effects accounts
for the different, and in some cases nonmonotonic, responses of the
two capture channels.

\section{Conclusions}
\label{sec:conclusions}

We have developed a framework for studying how dark-matter subhalos
modify relaxation-driven EMRI production in galactic nuclei. Modeling
each SH as an extended Plummer perturber, we derived the encounter
trajectory and velocity moments through second order in the SH scale
radius, verified the point-mass limit, and transformed the resulting
moments into orbit-averaged drift and diffusion coefficients for
coupled Fokker--Planck evolution in energy and angular momentum.

In the reference model, placing one percent of the enclosed DM mass in
SHs enhances CO diffusion, shortens the initial relaxation time near
$10^{-2}\,\mathrm{pc}$ by a factor of $8.0$, and
shifts the transition between relaxation- and GW-dominated evolution
toward more tightly bound orbits, reducing the critical semimajor axis
from $1.130\times10^{-2}\,\mathrm{pc}$ to
$8.939\times10^{-4}\,\mathrm{pc}$. Although this contracts the
region from which successful inspirals can occur, the enhanced supply
of COs toward the loss cone more than compensates for the contraction
in the reference nucleus, increasing the mean EMRI rate over the
initial $10^5\,\mathrm{yr}$ by a factor of $3.75$,
compared with $1.69$ for direct plunges. 

The broader scan over SH mass and density slope further shows that the EMRI
enhancement need not vary monotonically with the strength of SH
relaxation, because the rate is determined by the competition between
increased orbital supply and the reduced region in which GW emission
can dominate over further scattering. The rates calculated here
describe the early evolution of nuclei without external replenishment,
but they demonstrate that DM substructure can alter both EMRI and
direct-plunge production through its contribution to orbital relaxation.

\begin{acknowledgments}
We thank Yong Tang for his invaluable guidance.
\end{acknowledgments}

\bibliography{refs}

\onecolumngrid
\clearpage
\appendix

\section{Velocity diffusion coefficients for Plummer encounters}
\label{app:plummer_subhalo_diffusion}

For an encounter $i\leftarrow j$, the relative orbit determines the
size of the velocity change, while the orientation of the encounter
plane determines its projection onto the target velocity. We use the
notation of Sec.~\ref{sec:encounters}, with pair mass
$M_{\rm tot}$, incoming relative velocity
$\bm w$, and the Plummer scale $b$ appropriate to the
pair as specified in Sec.~\ref{subsec:nuclear_model}.

\subsection{Finite-size correction to the relative orbit}

We compare trajectories at the same incoming speed $w$ and impact
parameter $p$. The specific energy and angular momentum of the relative
motion are then fixed at $w^2/2$ and $h=pw$, respectively. Let
$u(\phi)=1/s$, where $\phi$ is measured from the periapsis of the
encounter, and denote derivatives with respect to $\phi$ by primes.
With $\dot s=-hu'$ and $\kappa=GM_{\rm tot}/h^2$, energy conservation
for the potential in Eq.~\eqref{eq:encounter_expansion} gives
\begin{equation}
 (u')^2=\frac{1}{p^2}-u^2+2\kappa u-\kappa b^2u^3+O(b^4).
 \label{eq:app_uprime}
\end{equation}
The unperturbed orbit is a hyperbola. We expand about it as
\begin{equation}
 u=u_0+b^2u_2+O(b^4),\qquad
 u_0(\phi)=\kappa(1+e_{\rm h}\cos\phi),\qquad
 e_{\rm h}=\sqrt{1+\eta^{-2}}.
 \label{eq:app_hyperbola}
\end{equation}
Here $e_{\rm h}>1$ describes the encounter, not the bound orbit about
the central black hole.

Differentiating Eq.~\eqref{eq:app_uprime} gives the equation for $u_2$.
Symmetry fixes its derivative at periapsis, and the energy constraint
at the turning point fixes its value there:
\begin{equation}
 u_2''+u_2=-\frac32\kappa u_0^2,\qquad
 u_2'(0)=0,\qquad u_2(0)=-\frac{u_0(0)^3}{2e_{\rm h}}.
 \label{eq:app_perturbation}
\end{equation}
The constant, $\cos\phi$, and $\cos 2\phi$ terms in the forcing give
\begin{equation}
 u_2(\phi)=\kappa^3\left[
 -\frac32\left(1+\frac{e_{\rm h}^2}{2}\right)
 -\frac{1+3e_{\rm h}^2}{2e_{\rm h}}\cos\phi
 -\frac32 e_{\rm h}\phi\sin\phi
 +\frac{e_{\rm h}^2}{4}\cos 2\phi\right].
 \label{eq:app_orbit_correction}
\end{equation}
The homogeneous $\cos\phi$ term enforces the last condition in
Eq.~\eqref{eq:app_perturbation}. In particular, fixing $p$ and $w$
allows the distance of closest approach to change.

The outgoing asymptote is the positive root $u(\phi_\infty)=0$.
For the hyperbola, $\phi_0=\arccos(-1/e_{\rm h})=\pi/2+\arctan\eta$
and $u_0'(\phi_0)=-1/p$. Expanding the root gives
\begin{equation}
 \phi_\infty=\phi_0-b^2\frac{u_2(\phi_0)}{u_0'(\phi_0)}+O(b^4)
             =\phi_0+p b^2u_2(\phi_0)+O(b^4).
 \label{eq:app_asymptote}
\end{equation}
The incoming asymptote is at $-\phi_\infty$, so the deflection is
$\theta=2\phi_\infty-\pi$. The coefficient of $-b^2/p^2$ in $\theta$ is
\begin{equation}
 \mathcal F(\eta)=-2p^3u_2(\phi_0).
 \label{eq:app_theta}
\end{equation}
This yields Eq.~\eqref{eq:theta_full}. Since $\mathcal F(\eta)>0$,
the finite Plummer radius reduces the deflection at fixed $p$ and $w$.
The corresponding relative velocity changes are given in
Eq.~\eqref{eq:relative_kicks}.

\subsection{Impact-parameter integrals}

At fixed $w$, the dependence of Eq.~\eqref{eq:local_encounter_moments}
on the impact parameter enters through three kernels,
\begin{equation}
 \mathcal K_a(w)=2\pi w\int_{p_{\min}}^{p_{\max}}p\,\dd p\,Y_a(p,w),
 \qquad a=1,2,3,
 \label{eq:app_kernel_definition}
\end{equation}
where $Y_1=\Delta w_\parallel$, $Y_2=(\Delta w_\parallel)^2$, and
$Y_3=(\Delta w_\perp)^2$ refer to the incoming relative velocity.
Only two of these integrals are independent. Since
$|\bm w+\Delta\bm w|=w$, each encounter satisfies
\begin{equation}
 (\Delta w_\parallel)^2+(\Delta w_\perp)^2=-2w\Delta w_\parallel.
 \label{eq:app_speed_conservation}
\end{equation}
This identity holds before the expansion in $b$ and hence at each order.

To integrate Eq.~\eqref{eq:relative_kicks}, let $p_0=GM_{\rm tot}/w^2$
and change variables from $p$ to $\eta=p_0/p$. The measure becomes
$p\,\dd p=-p_0^2\,\dd\eta/\eta^3$, reversing the limits. We use
\begin{equation}
 \eta_{\min}=\frac{p_0}{p_{\max}},\qquad
 \eta_{\max}=\frac{p_0}{p_{\min}},\qquad
 g(\eta)=\frac{\eta^2}{1+\eta^2}=\frac{p_0^2}{p^2+p_0^2}.
 \label{eq:app_kernel_limits}
\end{equation}
The point-mass terms integrate to multiples of $\ln g$ and $g$.
For the terms proportional to $b^2$, the two antiderivatives satisfy
\begin{equation}
 \frac{\dd\mathcal A_1}{\dd\eta}=\frac{\mathcal F(\eta)}{1+\eta^2},
 \qquad
 \frac{\dd\mathcal A_2}{\dd\eta}=g(\eta)\frac{\dd\mathcal A_1}{\dd\eta}.
 \label{eq:app_primitive_derivatives}
\end{equation}
In terms of the unperturbed asymptote angle
$\phi_0$, a convenient choice is
\begin{equation}
 \begin{aligned}
 \mathcal A_1(\eta)&=\frac{1}{2(1+\eta^2)}+3\eta\phi_0
   -\frac32\left(\phi_0^2-\frac{\pi^2}{4}\right),\\
 \mathcal A_2(\eta)&=\frac{10+11\eta^2}{4(1+\eta^2)^2}
   +\frac{3\eta(2\eta^2+3)}{2(1+\eta^2)}\phi_0
   -\frac94\left(\phi_0^2-\frac{\pi^2}{4}\right).
 \end{aligned}
 \label{eq:app_primitives}
\end{equation}
Keeping the cross term in $(\Delta w_\parallel)^2$ through $O(b^2)$
and using Eq.~\eqref{eq:app_speed_conservation} for the transverse kernel,
we obtain
\begin{align}
 \mathcal K_1(w)&=-2\pi w^2
  \left[p_0^2\ln g(\eta)-2b^2\mathcal A_1(\eta)\right]_{\eta_{\min}}^{\eta_{\max}}+O(b^4),
  \label{eq:app_K1}\\*
 \mathcal K_2(w)&=4\pi w^3
  \left[p_0^2g(\eta)-4b^2\mathcal A_2(\eta)\right]_{\eta_{\min}}^{\eta_{\max}}+O(b^4),
  \label{eq:app_K2}\\*
 \mathcal K_3(w)&=-2w\mathcal K_1(w)-\mathcal K_2(w).
  \label{eq:app_K3}
\end{align}

\subsection{Projection and local velocity moments}

The kernels refer to $\bm w$, whereas the moments in
Eq.~\eqref{eq:local_encounter_moments} refer to $\bm v_i$. Let
$\cos\gamma=\widehat{\bm v}_i\cdot\widehat{\bm w}$ and
$q_j=m_j/M_{\rm tot}$. Choose orthonormal vectors $\bm e_1$ and $\bm e_2$
perpendicular to $\bm w$ such that
$\widehat{\bm v}_i=\cos\gamma\,\widehat{\bm w}+\sin\gamma\,\bm e_1$.
Taking the azimuthal origin so that the transverse kick points along
$\bm e_1$ at $\beta=0$, we have
\begin{equation}
 \bm e_\perp(\beta)=\cos\beta\,\bm e_1+\sin\beta\,\bm e_2,\qquad
 \Delta\bm v_i=q_j\left[\Delta w_\parallel\widehat{\bm w}
                  +\Delta w_\perp\bm e_\perp(\beta)\right].
 \label{eq:app_dv_dw_relation}
\end{equation}
The projection along the target's initial velocity is therefore
\begin{equation}
 \Delta v_{\parallel,i}(\beta)=q_j\left[
 \Delta w_\parallel\cos\gamma+\Delta w_\perp\sin\gamma\cos\beta\right].
 \label{eq:app_dvpar_beta}
\end{equation}
The squared transverse change follows by subtraction as in
Eq.~\eqref{eq:target_kick_projections}.

A uniform average over $\beta$ removes the cross term in the square of
Eq.~\eqref{eq:app_dvpar_beta}. More generally, the transverse direction
has zero mean and a second moment proportional to the projector onto
the plane normal to $\bm w$:
\begin{equation}
 \langle\bm e_\perp\rangle_\beta=0,\qquad
 \langle\bm e_\perp\otimes\bm e_\perp\rangle_\beta
 =\frac12\left(\bm I-\widehat{\bm w}\otimes\widehat{\bm w}\right),
 \label{eq:app_azimuth_projector}
\end{equation}
where $\bm I$ is the identity tensor. This average is over the encounter
plane alone and imposes no symmetry on the field distribution.

At fixed $r$ and $t$, write $f_j=f_j(\bm v_j,r,t)$, normalized to the
number density $n_j$. Substituting Eqs.~\eqref{eq:app_K1}--\eqref{eq:app_K3}
into Eq.~\eqref{eq:local_encounter_moments} after the azimuthal average gives
\begin{align}
 D^{i\leftarrow j}[\Delta v_{\parallel,i}]
 &=q_j\int\dd^3v_j\,f_j\,\cos\gamma\,\mathcal K_1(w),
 \label{eq:app_Dvpar_general}\\*
 D^{i\leftarrow j}[(\Delta v_{\parallel,i})^2]
 &=q_j^2\int\dd^3v_j\,f_j\left[
 \cos^2\gamma\,\mathcal K_2(w)+\frac{\sin^2\gamma}{2}\mathcal K_3(w)\right],
 \label{eq:app_Dvpar2_general}\\*
 D^{i\leftarrow j}[(\Delta v_{\perp,i})^2]
 &=q_j^2\int\dd^3v_j\,f_j\left[
 \sin^2\gamma\,\mathcal K_2(w)+\frac{1+\cos^2\gamma}{2}\mathcal K_3(w)\right].
 \label{eq:app_Dvperp2_general}
\end{align}
Equation~\eqref{eq:app_Dvperp2_general} sums both transverse components,
which contribute equally for an isotropic field. For any $f_j$, adding
the two second moments removes the projection angle and leaves the
kernel $\mathcal K_2+\mathcal K_3$.

For a Maxwellian $f_j=n_j(2\pi\sigma_j^2)^{-3/2}\exp[-v_j^2/(2\sigma_j^2)]$
with one-dimensional dispersion $\sigma_j$, the substitution
$\bm v_j=\bm v_i-\bm w$ reduces all three moments to integrals over $w$.
For $k=0,1,2$,
\begin{equation}
 \int\dd^3v_j\,f_j\cos^k\gamma\,\mathcal K_a(w)
 =\frac{2\pi n_j}{(2\pi\sigma_j^2)^{3/2}}
 \int_0^\infty w^2\,\dd w\,e^{-(v_i^2+w^2)/(2\sigma_j^2)}
 \mathcal I_k\!\left(\frac{v_iw}{\sigma_j^2}\right)\mathcal K_a(w),
 \label{eq:app_maxwell}
\end{equation}
where $\mathcal I_k(z)=\int_{-1}^1 x^k e^{zx}\,\dd x
=(\dd/\dd z)^k(2\sinh z/z)$. By continuity,
$\mathcal I_0(0)=2$, $\mathcal I_1(0)=0$, and $\mathcal I_2(0)=2/3$.

\section{Point-mass limit and connection to the standard form}
\label{app:standard_limit}

We first set $b=0$ in Eqs.~\eqref{eq:app_K1}--\eqref{eq:app_K3} and
then take $p_{\min}\to0$ at fixed $p_{\max}$. In this order of limits,
only the endpoint values of $\ln g$ and $g$ enter. Define
\begin{equation}
 \lambda(w)=\frac{p_{\max}}{p_0}=\frac{p_{\max}w^2}{GM_{\rm tot}},\qquad
 L(w)=\ln(1+\lambda^2),\qquad Q(w)=\frac{\lambda^2}{1+\lambda^2}.
 \label{eq:point_mass_functions}
\end{equation}
Since $g(\eta_{\max})\to1$ and $g(\eta_{\min})=1/(1+\lambda^2)$,
the point-mass kernels are
\begin{equation}
 \mathcal K_1=-\frac{2\pi G^2M_{\rm tot}^2}{w^2}L,\qquad
 \mathcal K_2=\frac{4\pi G^2M_{\rm tot}^2}{w}Q,\qquad
 \mathcal K_3=\frac{4\pi G^2M_{\rm tot}^2}{w}(L-Q).
 \label{eq:point_mass_kernels}
\end{equation}

For an isotropic field, $f_j=f_j(v_j,r,t)$, take $\bm v_i$ as the
polar axis and write $x=\widehat{\bm v}_i\cdot\widehat{\bm v}_j$.
The azimuthal integral gives $\dd^3v_j=2\pi v_j^2\,\dd v_j\,\dd x$.
We trade $x$ for the relative speed $w$ using
\begin{equation}
 w^2=v_i^2+v_j^2-2v_iv_jx,\qquad
 \dd x=-\frac{w\,\dd w}{v_iv_j},\qquad
 \mu(w)\equiv\cos\gamma=\frac{w^2+v_i^2-v_j^2}{2v_iw}.
 \label{eq:point_mass_angle}
\end{equation}
Reversing the integration limits gives $w_-=|v_i-v_j|$ and
$w_+=v_i+v_j$ as the lower and upper bounds. In the drift integral
the angular factor is $\mu/w$; in the second moments the Jacobian
cancels the factor $1/w$ in Eq.~\eqref{eq:point_mass_kernels}.
The three angular integrals can thus be written as functions of
$(v_i,v_j,p_{\max})$:
\begin{align}
 \mathcal H_1&=\frac{1}{8v_j}\int_{w_-}^{w_+}\dd w\,
  \left(1+\frac{v_i^2-v_j^2}{w^2}\right)L(w),
 \label{eq:H_standard}\\*
 \mathcal H_2&=\frac{3}{8v_j}\int_{w_-}^{w_+}\dd w\,
  \left[(1-\mu^2)L(w)+(3\mu^2-1)Q(w)\right],
 \label{eq:H2_standard}\\*
 \mathcal H_3&=\frac{3}{4v_j}\int_{w_-}^{w_+}\dd w\,L(w)-\mathcal H_2.
 \label{eq:H3_standard}
\end{align}
The last relation follows because the terms proportional to $Q$ cancel
in the sum of the longitudinal and transverse second moments. This is
Eq.~\eqref{eq:app_K3} after angular integration.

Substitution into Eqs.~\eqref{eq:app_Dvpar_general}--\eqref{eq:app_Dvperp2_general}
gives the isotropic point-mass coefficients at finite $p_{\max}$:
\begin{align}
 D^{i\leftarrow j}[\Delta v_{\parallel,i}]
 &=-\frac{16\pi^2G^2m_jM_{\rm tot}}{v_i^2}
   \int_0^\infty\dd v_j\,v_j^2 f_j\,\mathcal H_1,
 \label{eq:Dvpar_standard_form}\\*
 D^{i\leftarrow j}[(\Delta v_{\parallel,i})^2]
 &=\frac{32\pi^2G^2m_j^2}{3v_i}
   \int_0^\infty\dd v_j\,v_j^2 f_j\,\mathcal H_2,
 \label{eq:Dvpar2_standard_form}\\*
 D^{i\leftarrow j}[(\Delta v_{\perp,i})^2]
 &=\frac{32\pi^2G^2m_j^2}{3v_i}
   \int_0^\infty\dd v_j\,v_j^2 f_j\,\mathcal H_3.
 \label{eq:Dvperp2_standard_form}
\end{align}
Here $f_j$ includes the field number density, and the last line sums
both transverse directions. No particular speed distribution was required.

\clearpage
\section{Energy and angular-momentum moments from the velocity moments}
\label{app:orbital_coefficients}

At a fixed position, the binding energy depends on the total speed,
whereas the angular momentum depends only on the velocity perpendicular
to the radius vector. The same kick changes both quantities. We first
compute the velocity projections needed for their joint evolution and
then average the resulting moments over the target orbit.

\subsection{Directional velocity moments}

For a single channel $i\leftarrow j$, write
$D[X]\equiv D^{i\leftarrow j}[X]=\lim_{\Delta t\to0}\langle X\rangle/\Delta t$,
where the average is over encounters at fixed radius $r$ and population
age $t$. In the radial, tangential, and orbit-normal directions $(r,t,n)$,
the initial target velocity has components $(v_{r,i},v_{t,i},0)$, with
$v_{t,i}\geq0$. We hold these axes fixed during the kick. The longitudinal
unit vector $\bm e_\parallel=\widehat{\bm v}_i$ generally differs from
the tangential unit vector $\bm e_t$:
\begin{equation}
 \bm e_\parallel\cdot\bm e_t=\frac{v_{t,i}}{v_i}.
 \label{eq:orbital_velocity_components}
\end{equation}
For $\alpha,\delta\in\{\parallel,t,n\}$, define
\begin{equation}
 d_\alpha=D[\Delta v_{\alpha,i}],\qquad
 S_{\alpha\delta}=D[\Delta v_{\alpha,i}\Delta v_{\delta,i}],\qquad
 S_\perp=D[(\Delta v_{\perp,i})^2].
 \label{eq:orbital_moment_definition}
\end{equation}
Here $S_\perp$ sums the two directions normal to $\bm v_i$, not those
normal to the radius vector. Equations~\eqref{eq:app_Dvpar_general}--\eqref{eq:app_Dvperp2_general}
give $d_\parallel$, $S_{\parallel\parallel}$, and $S_\perp$.

The other projections follow from the same azimuthal average.
With $W_\alpha=\widehat{\bm w}\cdot\bm e_\alpha$, Eq.~\eqref{eq:app_azimuth_projector} gives
\begin{align}
 d_\alpha&=q_j\int\dd^3v_j\,f_j\,\mathcal K_1(w)W_\alpha,
 \label{eq:orbital_velocity_drift}\\*
 S_{\alpha\delta}&=q_j^2\int\dd^3v_j\,f_j
 \left[\mathcal K_2(w)W_\alpha W_\delta
 +\frac{\mathcal K_3(w)}{2}\left(\bm e_\alpha\cdot\bm e_\delta-W_\alpha W_\delta\right)\right].
 \label{eq:orbital_velocity_tensor}
\end{align}
The diagonal projections give $S_{tt}$ and $S_{nn}$. In particular,
the mixed projection uses $W_\parallel=\cos\gamma$ and the direction
cosine in Eq.~\eqref{eq:orbital_velocity_components}.
We reconstruct the field distribution from number-conserving cell averages
and evaluate $f_j(E,R,t)$ at the field object's local orbital coordinates.
For an anisotropic field, the longitudinal and summed transverse variances
alone do not determine $S_{\parallel t}$.

\subsection{Changes in the orbital coordinates}

At the encounter position, $J^2=r^2v_{t,i}^2$ and
$J_c^2(E)=(GM_\bullet)^2/(2E)$. The variables of
Sec.~\ref{sec:physical_picture} can therefore be written as
\begin{equation}
 E=\frac{GM_\bullet}{r}-\frac{v_i^2}{2},\qquad
 R=\chi E v_{t,i}^2,\qquad \chi=\frac{2r^2}{(GM_\bullet)^2}.
 \label{eq:orbital_local_coordinates}
\end{equation}
Since the post-encounter squared angular momentum is
$r^2[(v_{t,i}+\Delta v_{t,i})^2+(\Delta v_{n,i})^2]$, the exact
increments at fixed $r$ are
\begin{align}
 \Delta E&=-v_i\Delta v_{\parallel,i}-\frac12|\Delta\bm v_i|^2,
 \label{eq:orbital_energy_kick}\\*
 \Delta R&=\chi\left\{v_{t,i}^2\Delta E+(E+\Delta E)
 \left[2v_{t,i}\Delta v_{t,i}+(\Delta v_{t,i})^2+(\Delta v_{n,i})^2\right]\right\}.
 \label{eq:orbital_R_kick}
\end{align}
All quantities without increments refer to the initial orbit.

The drift contains terms through second order in the velocity kick.
These quadratic terms give the It\^o correction. In particular, the
product of $\Delta E$ and $2v_{t,i}\Delta v_{t,i}$ in
Eq.~\eqref{eq:orbital_R_kick} contributes to the drift of $R$.
The two local drifts are
\begin{align}
 D[\Delta E]&=-v_i d_\parallel-\frac12(S_{\parallel\parallel}+S_\perp),
 \label{eq:orbital_AE_explicit}\\*
 D[\Delta R]&=\chi\left[v_{t,i}^2D[\Delta E]
 +E(2v_{t,i}d_t+S_{tt}+S_{nn})-2v_i v_{t,i}S_{\parallel t}\right].
 \label{eq:orbital_AR_explicit}
\end{align}
Although the initial normal velocity vanishes, its variance $S_{nn}$
contributes both to the change in $J^2$ and to the total velocity
variance in the energy drift. A negative $D[\Delta E]$ means that the
orbit becomes less tightly bound.

Only products of the linear increments enter the second moments at the
same order. With
\begin{equation}
 \Delta E^{(1)}=-v_i\Delta v_{\parallel,i},\qquad
 \Delta R^{(1)}=\chi\left[v_{t,i}^2\Delta E^{(1)}+2E v_{t,i}\Delta v_{t,i}\right],
 \label{eq:orbital_linear_kicks}
\end{equation}
we obtain
\begin{align}
 D[(\Delta E)^2]&=v_i^2 S_{\parallel\parallel},
 \label{eq:orbital_BEE_explicit}\\*
 D[\Delta E\Delta R]&=\chi\left[v_{t,i}^2D[(\Delta E)^2]
    -2E v_i v_{t,i}S_{\parallel t}\right],
 \label{eq:orbital_BER_explicit}\\*
 D[(\Delta R)^2]&=\chi^2\left[v_{t,i}^4D[(\Delta E)^2]
    -4E v_i v_{t,i}^3S_{\parallel t}+4E^2v_{t,i}^2 S_{tt}\right].
 \label{eq:orbital_BRR_explicit}
\end{align}
The mixed moment can have either sign. The second moments carry no
factor of $1/2$; the factors in the Fokker--Planck operator appear
explicitly in Eq.~\eqref{eq:fp_flux}.

\subsection{Orbital average}

For the bound Kepler orbit, let $J=\sqrt{GM_\bullet aR}$ and $P=2\pi a^{3/2}/\sqrt{GM_\bullet}$.
With true anomaly $\phi$ measured from periapsis and time $\tau$ along
the orbit, the local state and residence time are
\begin{equation}
 r(\phi)=\frac{aR}{1+e\cos\phi},\qquad
 v_{r,i}(\phi)=\frac{GM_\bullet}{J}e\sin\phi,\qquad
 v_{t,i}(\phi)=\frac{J}{r(\phi)},\qquad
 \frac{\dd\tau}{\dd\phi}=\frac{r(\phi)^2}{J}.
 \label{eq:orbital_anomaly}
\end{equation}
For any of the five orbital increments $X$ in
Eq.~\eqref{eq:moment_convention}, we sum over field species and
average with this time weight:
\begin{equation}
 \overline{D_i[X]}(E,R,t)=\frac{1}{P}
 \sum_{j\in\{\CO,\SH\}}\int_0^{2\pi}\frac{r(\phi)^2}{J}\,
 D^{i\leftarrow j}[X]\bigl(r(\phi),v_{r,i}(\phi),v_{t,i}(\phi),t\bigr)\,\dd\phi.
 \label{eq:orbital_average_explicit}
\end{equation}
The population age $t$ is fixed during the integration, which includes
both the inward and outward branches. For a circular orbit the local
state is constant, so the average equals the local moment. Applying
Eq.~\eqref{eq:orbital_average_explicit} to the two drifts and three
second moments gives $A_{E,i}$, $A_{R,i}$, $B_{EE,i}$, $B_{ER,i}$,
and $B_{RR,i}$ in Eq.~\eqref{eq:fp_flux}.

\end{document}